\documentclass[11pt]{article}
\usepackage[hmargin=1in,vmargin=0.90in]{geometry}
\usepackage{amsmath,amssymb,amsthm,hyperref}
\newtheorem{theorem}{Theorem}
\newtheorem{lemma}{Lemma}

\title{A rank-cut bound for the four-state rendezvous time}
\author{xinping su}
\date{}
\hypersetup{hidelinks,pdftitle={A rank-cut bound for the four-state rendezvous time},pdfauthor={xinping su}}
\begin{document}
\maketitle
\begin{abstract}
For a synchronizing automaton on $n\ge4$ states, let $T_4$ be the minimum length of a word that merges some four distinct starting states. We prove $T_4\le (81/242)n^2+3n+1$ for arbitrary finite alphabets. This lowers the quadratic coefficient from the bound of approximately $0.459$ obtained by Behague and Johnson to less than $0.335$. The argument cuts a low-rank word just before a triple fibre can first occur. A rank bound on the remaining suffix then forces the prefix to contain many fibres of size two. Compressing two of these gives a four-state rendezvous.
\end{abstract}

\section{The rendezvous problem}
Let $A$ be a complete deterministic automaton on $Q$, $|Q|=n$, with an
arbitrary finite alphabet. Words act from left to right. Its $k$-set
rendezvous time $T_k$ is the least length of a word merging some $k$
distinct states; the starting set and endpoint are both free. The rank
of a word $u$ is $|Qu|$. Throughout, $A$ is assumed synchronizing.

\begin{theorem}\label{main}
For every synchronizing complete deterministic automaton on $n\ge4$
states, with any finite alphabet,
\[
                  T_4\le \frac{81}{242}\,n^2+3n+1.
\]
The coefficient is $81/242=0.3347107438\ldots$.
\end{theorem}

Behague and Johnson~\cite{BJ} use ranks, heavy fibres and a graph of pairs to bound rendezvous times. Their Claim~5.1 (arXiv version) already produces four merging states in one branch of the argument for triples. Here that branch terminates the construction. A second opportunity arises by cutting a word at a time when every fibre is known to have size at most two (Lemma~\ref{cut}). A conjectured linear bound is $T_4\le2n+1$; see Zhang~\cite{Zhang}, supplementary Conjecture~S1.2.

We use the classical Frankl--Pin compression theorem in its standard
form (also stated as Theorem~1 of~\cite{BJ}): in a synchronizing
$n$-state automaton, any set of $h\ge2$ states
can be strictly compressed by a word of length at most
$\binom{n-h+2}{2}$. This compression bound will be applied to image points selected by the sizes of their fibres.

\section*{Three elementary ingredients}

\begin{lemma}[Counting good pairs]\label{pairs}
Fix a horizon $H$ and a target $k\ge3$. Call a pair $\{x,y\}$ good if
some word of length at most $H$ has at least $k$ preimages in its union.
If this graph has minimum degree at least $r-1$, where $r\ge2$, then
\[
                 T_k\le H+\frac{n(n-r)}2+1.
\]
\end{lemma}
\begin{proof}
There are at least $n(r-1)/2$ good pairs. Choose a good pair of minimum
merging distance $d$. The $d-1$ later nonsingleton pairs on a shortest
merging path are distinct and nongood, since any good pair there would
have a smaller distance. Thus $d\le\binom n2-n(r-1)/2+1$.
Prepend the word witnessing goodness. Its preimages include at least
$k$ distinct states, all merged by the resulting word. The additive one counts the last transition to a singleton.
\end{proof}

\begin{lemma}[The short-rank triple estimate]\label{triple}
Assume strong connectivity and put
\[
                    r=\min_{|u|\le n}|Qu|.
\]
If $r\ge2$, then
\[
                    T_3\le n+\frac{n(n-r)}2+1.                 \tag{1}
\]
Also, if $n\ge4$, then $r\le n-2$.
\end{lemma}
\begin{proof}
A singular letter has a fibre of size at least two. Strong connectivity
allows its image to be sent to each $v\in Q$ using at most $n-1$ further
letters. The resulting word $u_v$ has length at most $n$, a fibre of size
at least two at $v$, and at least $r$ image points. For every other
$x\in Qu_v$, the pair $\{v,x\}$ has at least three preimages under
$u_v$. Lemma~\ref{pairs} applies with $H=n$ and $k=3$.

For the last assertion, some letter already lowers the rank below $n$.
If necessary compress its $(n-1)$-element image in at most three more
steps by Frankl--Pin. A word of length at most four has rank at most
$n-2$; four is at most $n$.
\end{proof}

\begin{lemma}[A prefix with only pairs]\label{double}
Suppose a word $p$ has rank $q\le n-2$ and all its nonempty fibres have
size at most two. Then
\[
                   T_4\le |p|+\binom{q+2}{2}.                 \tag{2}
\]
\end{lemma}
\begin{proof}
Exactly $n-q$ of the image points have two preimages. This follows by
subtracting the number of fibres from their total cardinality $n$.
There are at least two such image points. Compress their set using
Frankl--Pin; two fibres of size two then merge into one fibre of size
at least four. The suffix costs at most
$\binom{n-(n-q)+2}{2}=\binom{q+2}{2}$.
\end{proof}

The same four-state merge appears in Claim~5.1 of~\cite{BJ}. Here the prefix length is a parameter. The upper bound of two on fibre sizes is what makes the double-fibre count exact.

\section*{A bridge when a triple is already inexpensive}
The next lemma retains the lower-order terms in the passage from three to four states in~\cite{BJ}.

\begin{lemma}\label{bridge}
For strongly connected synchronizing automata with $n\ge4$,
\[
               T_4\le T_3+(2-\sqrt3)n^2+2n.                  \tag{3}
\]
More particularly, with $t=T_3$, $L=t+n-1$ and
$R=\min_{|u|\le L}|Qu|$, one always has
\[
               T_4\le t+n+\frac{n(n-R)}2.                    \tag{4}
\]
\end{lemma}
\begin{proof}
If a word of length at most $L$ already has a four-fibre, all the claimed
bounds with extra nonnegative costs hold directly. Otherwise $R\ge2$.
A word of length $t$ with a triple fibre can be followed by a path of
length at most $n-1$ to each $v\in Q$. The resulting word has rank at
least $R$. Each $v$ therefore has at least $R-1$ good partners for
$k=4$ and horizon $L$. Lemma~\ref{pairs} yields (4), or equivalently
\[
                    T_4\le L+B(R),\quad B(R)=n(n-R)/2+1.
\]

If $R\le n-4$, take a word of rank $R$ within that horizon. In the
absence of a four-fibre, its fibres have sizes $1,2,3$. At least
$(n-R)/2\ge2$ image points have fibres of size at least two. Compressing
these image points yields
\[
                    T_4\le L+A(R),\quad
                    A(R)=\frac{(n+R+4)(n+R+2)}8.
\]
Here $A$ increases and $B$ decreases. They intersect at
$\rho=-3(n+1)+\sqrt{12n^2+12n+9}\in(0,n)$, and
\[
 \min(A(R),B(R))\le B(\rho)
 \le (2-\sqrt3)n^2+n+1,
\]
using $\sqrt{12n^2+12n+9}\ge2\sqrt3\,n+1$.
If $R>n-4$, instead use $B(R)<2n+1\le(2-\sqrt3)n^2+n+1$;
the last inequality holds for $n\ge4$ because $2-\sqrt3\ge1/4$.
Adding $L=t+n-1$ proves (3).
\end{proof}

\section*{Cutting before the first triple}

\begin{lemma}\label{cut}
Let $t=T_3>n$, $r=\min_{|v|\le n}|Qv|$, and
$R=\min_{|u|\le t+n-1}|Qu|$. If $r-R\ge2$, then
\[
             T_4\le t-1+\binom{n-r+R+2}{2}.                  \tag{5}
\]
Strong connectivity is not needed for this lemma.
\end{lemma}
\begin{proof}
Choose a word $u$ of rank $R$ in the stated horizon. Write $u=pv$ with
$|p|=\min(|u|,t-1)$. Then $|p|<t$ and $|v|\le n$.
Consequently all fibres of $p$ have size at most two, while
$\operatorname{rank}(v)\ge r$.

For any subset $S\subseteq Q$, adding its omitted states can increase
its image under $v$ by at most $n-|S|$. Thus
$|Qv|\le|Sv|+n-|S|$. With $S=Qp$ this gives
\[
             q:=|Qp|\le |Qpv|+n-|Qv|\le R+n-r\le n-2.
\]
This is the usual product-rank inequality, with the literal cut and its
length restrictions retained. Apply Lemma~\ref{double} to $p$ and use
the monotonicity of $\binom{q+2}{2}$ in $q$.
\end{proof}

\section*{Combining the outcomes}
\begin{proof}[Proof of Theorem~\ref{main} in the strongly connected case]
Write $c=81/242$, $\beta=2-\sqrt3$, and $t=T_3$.
If $t\le n$, (3) gives $T_4\le\beta n^2+3n$, which is below the
desired bound because $\beta<1/3<c$.

Suppose now that $t>n$, and use $r,R$ as in Lemma~\ref{cut}.
Every word of length at most $n$ has fibres of size at most two, so
$r\ge\lceil n/2\rceil\ge2$. Lemma~\ref{triple} also gives $r\le n-2$.

If $r<9n/11$, a minimum-rank word of length at most $n$ satisfies
Lemma~\ref{double}, and
\[
 T_4\le n+\binom{r+2}{2}
       \le \frac{81}{242}n^2+\frac{49}{22}n+1
       \le c n^2+3n+1.                                      \tag{6}
\]
The prefix and its compressing suffix have already merged four states.

It remains to consider $r\ge9n/11$. By (1),
\[
                         t\le n+\frac{n^2}{11}+1.            \tag{7}
\]
If $R\ge17n/33$, equation (4) and (7) give
\[
 T_4\le\left(\frac1{11}+\frac8{33}\right)n^2+2n+1
       =\frac{n^2}{3}+2n+1\le c n^2+3n+1.                    \tag{8}
\]
If instead $R<17n/33$, then $r-R>10n/33>1$. Since $r-R$ is an
integer, it is at least two, so Lemma~\ref{cut} applies. Moreover
$n-r+R<23n/33$. Therefore
\begin{align*}
 T_4&\le n+\frac{n^2}{11}
          +\frac12\left(\frac{23n}{33}+2\right)
                   \left(\frac{23n}{33}+1\right)\\
     &=\frac{727}{2178}n^2+\frac{45}{22}n+1
       \le\frac{729}{2178}n^2+3n+1
        =c n^2+3n+1.                                       \tag{9}
\end{align*}
All cases are covered. The rational cutoffs were chosen for transparent
inequalities, rather than to optimize the last decimal of the coefficient.
\end{proof}

\begin{proof}[Removing strong connectivity]
Every synchronizing automaton has a unique sink strongly connected
component $C$, reachable from every state. Its restriction is synchronizing.
Let $m=|C|$. If $m\ge4$, choose four starting states in $C$ and apply
the preceding result there, obtaining
$T_4(A)\le c m^2+3m+1\le c n^2+3n+1$.
If $m\le3$, select all states of $C$ and $4-m$ others. Bring the selected
outside images into $C$ successively, using at most $n-m$ letters each.
Images already in $C$ stay there. Reset $C$ in at most $(m^3-m)/6$
letters by Frankl--Pin. The total is at most
$(4-m)(n-m)+(m^3-m)/6\le3(n-1)$, which suffices.
\end{proof}

\section*{Verification and code availability}
The companion Lean~4 project formalizes the product-rank inequality on finite maps, the prefix cut on words, the count of double fibres, and the final case split given its five input inequalities. The pair-graph argument, the use of Frankl--Pin compression and the reduction to a sink component are proved in the text. Two Python scripts check finite instances and replay explicit words. The code and the pinned dependencies are identified at \url{https://github.com/piggy20060821/my-result/tree/main/cerny/four-state-rendezvous}.

\paragraph{AI disclosure.}
OpenAI Codex helped select the four-state rendezvous bound as a subproblem. It developed the cut before the earliest triple, the double-fibre argument at that cut, and the case split yielding the stated coefficient. It drafted the exposition, wrote the Lean lemmas and the Python checks, and used them to check the parts identified above.
\end{document}